\documentclass[aps,prl,twocolumn,showpacs,amsmath,amssymb,floatfix,footinbib,superscriptaddress,times]{revtex4-2}
\usepackage[english]{babel}
\usepackage[utf8]{inputenc}
\usepackage[usenames,dvipsnames]{color}
\usepackage{graphicx}
\usepackage{amsmath,amssymb,amsfonts}
\usepackage{multirow,color,xcolor,bm,tabularx,psfrag,dcolumn,datetime,fancyhdr,comment}
\usepackage[bookmarksopen,bookmarksnumbered,colorlinks=true,citecolor=blue, linkcolor=blue, urlcolor=blue]{hyperref}
\usepackage[percent]{overpic}
\usepackage{physics}
\usepackage{circuitikz}
\usepackage{graphics,graphicx,epsfig,ulem,epstopdf,bm,longtable,url,geometry,datetime}
\def\footnoterule{\kern -1mm \hrule width 6.0cm \kern 2.2mm}
\usepackage{tikz,xcolor,hyperref}
\definecolor{lime}{HTML}{A6CE39}
\DeclareRobustCommand{\orcidicon}{%
    \begin{tikzpicture}
    \draw[lime, fill=lime] (0,0)
    circle [radius=0.16] node[white]
   {{\fontfamily{qag}\selectfont \tiny ID}};\draw[white, fill=white] (-0.0625,0.095)
    circle [radius=0.007];
    \end{tikzpicture}
    \hspace{-2mm}}
\foreach \x in {A, ..., Z}
{\expandafter\xdef\csname orcid\x\endcsname{\noexpand\href{https://orcid.org/\csname orcidauthor\x\endcsname}{\noexpand\orcidicon}}}

\begin{document}

\title{A Transmission-Line Quantum Battery with Impedance-Matched Collective Dissipation}

\author{Liang Luo}
\affiliation{Center for Quantum Materials and Computational Condensed Matter Physics, Faculty of Science, Kunming University of Science and Technology, Kunming, 650500, PR China}
\affiliation{Department of Physics, Faculty of Science, Kunming University of Science and Technology, Kunming, 650500, PR China}

\author{Shun-Cai Zhao\orcidA{}}
\email[Corresponding author: ]{zsczhao@126.com.}
\affiliation{Center for Quantum Materials and Computational Condensed Matter Physics, Faculty of Science, Kunming University of Science and Technology, Kunming, 650500, PR China}
\affiliation{Department of Physics, Faculty of Science, Kunming University of Science and Technology, Kunming, 650500, PR China}
\begin{abstract}
Collective coupling to a common waveguide can accelerate quantum-battery charging while enhancing radiative leakage. We study a transmission-line quantum battery comprising a charger and \(N\) harmonic-oscillator storage modes coupled through a broadband collective dissipative channel. On resonance, the long-time mean battery energy is maximized when the collective-battery and charger linewidths are matched. This generalized impedance-matching condition requires the individual battery coupling to scale as \(N^{-1/2}\), fixing the bright-mode linewidth at \(2\gamma_0\), independent of \(N\), while the charger and battery each retain energy \(\hbar\omega/4\). Within the nonsecular bandwidth of the common channel, detuning shifts the conjugate-matching frequency to the midpoint of the two resonances, destroys exact dark-mode protection, and replaces asymptotic storage by finite-time capture. The optimal transient coupling then generally differs from linewidth matching. We formulate a realization using spatially separated \(LC\) resonators coupled to a coplanar transmission line.
\end{abstract}

\maketitle
\emph{\textbf{Introduction}.---}
Quantum batteries (QBs) have become an active topic in quantum thermodynamics since the framework introduced by Alicki and Fannes \cite{Alicki2013}. Early studies mainly considered unitary charging in closed systems and showed that collective interactions can enhance charging power \cite{Binder2015,Campaioli2017,Le2018,Andolina2019}. A physical battery, however, is necessarily coupled to external degrees of freedom. This observation has motivated studies of dissipation and self-discharge \cite{Farina2019,Carrega2020}, non-Markovian memory effects \cite{Kamin2020,Li:22}, reservoir-assisted stabilization and switching \cite{Santos2019,Santos2020}, and collective charging through a common environment \cite{Quach2020,PhysRevB.111.085410,Carrasco2022}.

Collective coupling does not improve charging in isolation. When several oscillators radiate into a common one-dimensional waveguide, interference among their emission amplitudes selects a bright collective channel. In the phase-matched Markovian limit, its radiative linewidth grows linearly with the number of battery units at fixed single-unit coupling \cite{Dicke1954,Dinc2023}. The same channel that accelerates transient energy transfer can therefore rapidly return energy to the waveguide, reducing the amount retained by the battery \cite{PhysRevLett.134.130401}. This competition is relevant to modular circuit-QED architectures, where superconducting resonators provide controllable bosonic storage modes coupled through engineered microwave environments \cite{Blais2021,Koch2007,Nigg2012}. The resulting design problem is not simply to maximize the collective charging rate, but to balance that rate against collective radiative loss.

Impedance matching provides a natural language for this balance. In a classical circuit, conjugate matching of source and load impedances maximizes power delivered to the load \cite{Li2008Voltage}. Related matching conditions have been formulated for quantum and non-Hermitian networks in terms of their effective response operators \cite{Slepyan2015,PhysRevResearch.4.L042023,Wang2024}. Here the charger acts as an effective source, whereas the collective battery mode selected by the waveguide acts as a load. The matching condition does not remove dissipation without cost. Instead, it fixes the relative radiative couplings at the point where the long-time energy transferred to the battery is maximal for the charging protocol considered here.

We apply this idea to a transmission-line QB composed of one charger mode and \(N\) harmonic-oscillator battery modes coupled through a common waveguide channel. After eliminating the waveguide in the broadband Born--Markov regime, we identify the collective battery mode and the associated bright and dark hybrid modes. On resonance, direct optimization of the stored energy gives the generalized impedance-matching condition. At matching, the coupling of each battery unit scales as \(N^{-1/2}\), preventing the bright-mode linewidth from growing with \(N\) and fixing it at \(2\gamma_0\). We then consider detunings within the nonsecular bandwidth of the engineered collective channel. Conjugate matching fixes the linewidth balance and operating frequency, whereas the transient initial-value problem yields a distinct optimum for finite-time capture. Finally, we present a circuit realization with spatially separated \(LC\) resonators coupled individually to a coplanar transmission line.


\begin{figure*}[t]
\centering
\begin{minipage}[c]{0.46\textwidth}
\centering
\includegraphics[width=\linewidth]{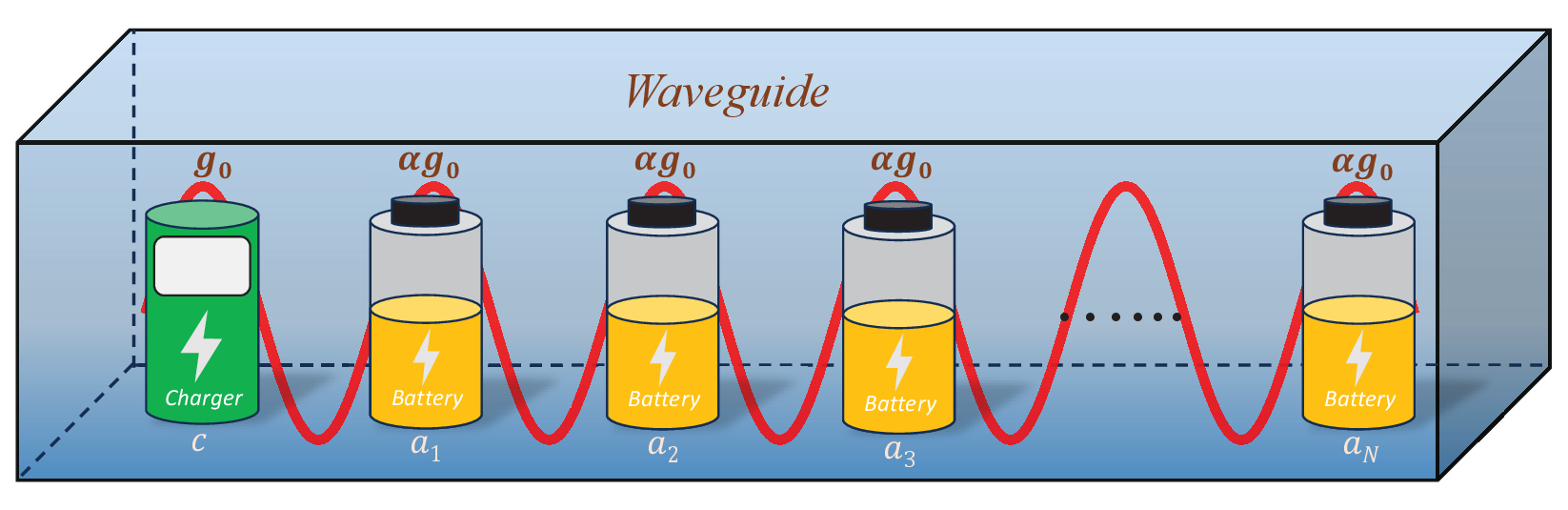}
\end{minipage}
\hfill
\begin{minipage}[c]{0.45\textwidth}
\centering
\resizebox{\linewidth}{!}{
\begin{circuitikz}[american,scale=0.92]

\draw[very thick,->] (-3.2,3.2) -- (8,3.2);
\node[above] at (2.8,3.3) {\small Transmission line};
\node[right] at (8,3.2) {\(\cdots\)};

\draw (-2.6,3.2)
      to[C,l_=\small \(C_{0c}\)] (-2.6,2.35)
      coordinate (cnode);
\draw (cnode) -- (-3.15,2.35)
      to[L,l_=\small \(L_c\)] (-3.15,0.55)
      node[ground]{};
\draw (cnode) -- (-2.05,2.35)
      to[C,l=\small \(C_c\)] (-2.05,0.55)
      node[ground]{};
\node[below] at (-2.6,-0.10) {\small Charger \(c\)};

\draw (0.5,3.2)
      to[C,l_=\small \(C_{01}\)] (0.5,2.35)
      coordinate (a1node);
\draw (a1node) -- (0.05,2.35)
      to[L,l_=\small \(L_{a_1}\)] (0.05,0.55)
      node[ground]{};
\draw (a1node) -- (0.95,2.35)
      to[C,l=\small \(C_{a_1}\)] (0.95,0.55)
      node[ground]{};
\node[below] at (0.5,0.20) {\small \(a_1\)};

\draw (3.3,3.2)
      to[C,l_=\small \(C_{02}\)] (3.3,2.35)
      coordinate (a2node);
\draw (a2node) -- (2.85,2.35)
      to[L,l_=\small \(L_{a_2}\)] (2.85,0.55)
      node[ground]{};
\draw (a2node) -- (3.75,2.35)
      to[C,l=\small \(C_{a_2}\)] (3.75,0.55)
      node[ground]{};
\node[below] at (3.3,0.20) {\small \(a_2\)};

\node at (5.05,1.55) {\(\cdots\)};

\draw (6.6,3.2)
      to[C,l_=\small\( $\ldots$ ~C_{0N}\)] (6.6,2.35)
      coordinate (aNnode);
\draw (aNnode) -- (6.15,2.35)
      to[L,l_=\small \(L_{a_N}\)] (6.15,0.55)
      node[ground]{};
\draw (aNnode) -- (7.05,2.35)
      to[C,l=\small \(C_{a_N}\)] (7.05,0.55)
      node[ground]{};
\node[below] at (6.6,0.20) {\small \(a_N\)};
\node[blue] at (3.5,-0.4) {\small Battery resonators};
\end{circuitikz}}
\end{minipage}
\caption{\label{fig:architecture}
Transmission-line quantum battery.
(a) A charger mode \(c\) and \(N\) battery modes \(a_n\) are located along a common one-dimensional waveguide. The charger--waveguide coupling is \(g_0\), and the coupling of each identical battery unit is \(\alpha g_0\). The resonator positions are chosen to phase match their emission at the working frequency.
(b) Circuit realization with spatially separated \(LC\) resonators coupled individually to a coplanar transmission line through capacitors \(C_{0j}\). The battery resonators are not directly connected to one another; their collective interaction is mediated by the transmission line.}
\end{figure*}
\emph{\textbf{Model and collective dynamics}.---}
As shown in Fig.~\ref{fig:architecture}(a), a charger mode \(\hat c\) of frequency \(\omega_c\) and \(N\) identical battery modes \(\hat a_n\) of frequency \(\omega_a\) couple to a common one-dimensional waveguide. Setting \(\hbar=1\), the Hamiltonian is
\begin{equation}
\hat H=\hat H_S+\hat H_R+\hat H_I,
\end{equation}
with
\begin{align}
\hat H_S&=\omega_c\hat c^\dagger\hat c
+\omega_a\sum_{n=1}^{N}\hat a_n^\dagger\hat a_n,
\label{eq:system-hamiltonian}\\
\hat H_R&=\int dk\,\omega_k\hat b_k^\dagger\hat b_k,
\label{eq:reservoir-hamiltonian}\\
\hat H_I&=\int dk\left[
g_c(k)e^{ikx_c}\hat c
+\sum_{n=1}^{N}g_n(k)e^{ikx_n}\hat a_n
\right]\hat b_k^\dagger+\mathrm{H.c.},
\label{eq:interaction-hamiltonian}
\end{align}
where \(\hat b_k\) annihilates a waveguide mode and \(x_c,x_n\) are the resonator positions. Near the working wave number \(k_0\), we take \(g_c(k_0)=g_0\) and \(g_n(k_0)=\alpha g_0\), with real \(\alpha\). 

Let
\begin{equation}
\bar\omega=\frac{\omega_c+\omega_a}{2},
\quad
\bar k=k(\bar\omega),
\quad
d_{\max}=\max_{j,l}|x_j-x_l|.
\end{equation}
Constructive interference and negligible retardation require
\begin{equation}
\bar k(x_j-x_l)=2\pi m_{jl},
~m_{jl}\in\mathbb Z,
~
\gamma_B\frac{d_{\max}}{v_g}\ll1,
~
|\Delta|\frac{d_{\max}}{v_g}\ll1.
\label{eq:phase-and-markov}
\end{equation}
The last condition ensures that the propagation phase remains approximately
frequency independent across the charger--battery splitting
\(\Delta=\omega_a-\omega_c\).

For a flat zero-temperature spectrum, the rotating-wave and Born--Markov approximations yield \cite{10.1093/acprof:oso/9780199213900.001.0001}
\begin{equation}
\dot{\hat\rho}
=-i[\hat H_S,\hat\rho]+\mathcal D[\hat L]\hat\rho,
\qquad
\hat L=\sqrt{\gamma_0}
\left(\hat c+\alpha\sum_{n=1}^{N}\hat a_n\right),
\label{eq:master}
\end{equation}
where
\begin{equation}
\mathcal D[\hat O]\hat\rho
=\hat O\hat\rho\hat O^\dagger
-\frac{1}{2}\{\hat O^\dagger\hat O,\hat\rho\}.
\end{equation}
Here \(\gamma_0=2\pi|g_0|^2\), with the waveguide density of states absorbed into \(g_0\), and each battery unit has linewidth \(\alpha^2\gamma_0\).

At finite detuning, Eq.~\eqref{eq:master} describes an engineered broadband
collective Lindblad channel rather than the fully secular Davies limit. A
coarse-grained microscopic derivation gives a cross-damping factor
\begin{equation}
f_T(\Delta)
=
\operatorname{sinc}\left(\frac{\Delta T}{2}\right)
\label{eq:coarse-graining-factor}
\end{equation}
for a coarse-graining time \(T\). The rank-one jump operator in
Eq.~\eqref{eq:master} is recovered when
\begin{equation}
\tau_B\ll T\ll\gamma_B^{-1},
\qquad
|\Delta|T\ll1,
\label{eq:coarse-graining-window}
\end{equation}
where \(\tau_B\) is the waveguide correlation time. Equivalently, with
effective bandwidth \(\mathcal B=\tau_B^{-1}\), the detuned analysis requires
\begin{equation}
\max\{\gamma_B,|\Delta|\}\ll\mathcal B,
\qquad
|\Delta|\frac{d_{\max}}{v_g}\ll1.
\label{eq:detuning-validity}
\end{equation}
Outside this nonsecular bandwidth, the cross-damping term is reduced and the
single collective jump operator must be replaced by the coarse-grained
dissipator derived in the Supplemental Material. Local parasitic losses are
neglected here to isolate the collective waveguide dynamics.

The waveguide selects the normalized battery mode
\begin{equation}
\hat A=\frac{1}{\sqrt N}\sum_{n=1}^{N}\hat a_n,
\qquad [\hat A,\hat A^\dagger]=1,
\label{eq:collective-mode}
\end{equation}
while the remaining \(N-1\) orthogonal modes \(\hat A_\mu^\perp\) do not enter \(\hat L\). Defining \(\beta=\alpha\sqrt N\), we have
\begin{equation}
\hat L=\sqrt{\gamma_0}(\hat c+\beta\hat A).
\end{equation}

The hybrid bright and dark modes are \cite{PhysRevLett.134.133603}
\begin{equation}
\hat B=\frac{\hat c+\beta\hat A}{\sqrt{1+\beta^2}},
\qquad
\hat D=\frac{\beta\hat c-\hat A}{\sqrt{1+\beta^2}},
\label{eq:bright-dark}
\end{equation}
so that
\begin{equation}
\hat L=\sqrt{\gamma_B}\,\hat B,
\qquad
\gamma_B=(1+\beta^2)\gamma_0
=\gamma_0+N\alpha^2\gamma_0.
\label{eq:bright-decay}
\end{equation}
Thus, the bright-mode linewidth grows linearly with \(N\) at fixed \(\alpha\).

On resonance, \(\omega_c=\omega_a=\omega\),
\begin{equation}
\hat H_S=\omega\left(
\hat B^\dagger\hat B+\hat D^\dagger\hat D
+\sum_{\mu=1}^{N-1}
\hat A_{\mu}^{\perp\dagger}\hat A_\mu^\perp
\right).
\label{eq:transformed-hamiltonian}
\end{equation}

Hence, \(\hat D\) is absent from the jump operator and is also an eigenmode of \(\hat H_S\), making it strictly dark. For a finite detuning
\begin{equation}
\Delta=\omega_a-\omega_c,
\label{eq:detuning}
\end{equation}
the active-sector Hamiltonian becomes
\begin{align}
\hat H_{BD}
={}&
\frac{\omega_c+\beta^2\omega_a}{1+\beta^2}
\hat B^\dagger\hat B
+
\frac{\beta^2\omega_c+\omega_a}{1+\beta^2}
\hat D^\dagger\hat D
\notag\\
&-
\frac{\beta\Delta}{1+\beta^2}
\left(\hat B^\dagger\hat D+\hat D^\dagger\hat B\right).
\label{eq:detuned-BD-hamiltonian}
\end{align}

Although only \(\hat B\) radiates directly, detuning mixes it coherently with \(\hat D\), removing exact dark-mode protection. The modes \(\hat A_\mu^\perp\) remain decoupled and unoccupied for the symmetric initial states considered below.

The circuit in Fig.~\ref{fig:architecture}(b) realizes this structure with spatially separated \(LC\) resonators coupled individually to a transmission line. Resonator \(j\) has
\begin{equation}
\hat H_j=\Omega_j
\left(\hat a_j^\dagger\hat a_j+\frac{1}{2}\right),
\qquad
\Omega_j=\frac{1}{\sqrt{L_j(C_j+C_{0j})}},
\label{eq:lc-hamiltonian}
\end{equation}
where \(C_{0j}\) is its coupling capacitance to a line of impedance \(Z_0\). In the weak-coupling regime, the induced linewidth is approximately \cite{Honl2022}
\begin{equation}
\kappa_j=
\frac{\Omega_j^2C_{0j}^{\,2}Z_0}{C_j+C_{0j}}.
\label{eq:individual-linewidth}
\end{equation}
The resonators are not directly connected: \(L_j(C_j+C_{0j})\) sets their frequencies, \(C_{0j}\) controls their linewidths, and the transmission line mediates their collective interaction. Under Eq.~\eqref{eq:phase-and-markov}, the circuit realizes the collective Markovian channel in Eq.~\eqref{eq:master}.

\emph{\textbf{Impedance matching and finite-time capture}.---}
We first consider a resonant charger and battery,
\(\omega_c=\omega_a=\omega\), with one initial charger excitation,
\begin{equation}
|\psi_0\rangle=\hat c^\dagger|0\rangle
=\frac{|1\rangle_B|0\rangle_D+
\beta|0\rangle_B|1\rangle_D}{\sqrt{1+\beta^2}}.
\label{eq:initial}
\end{equation}

The orthogonal battery modes remain in vacuum. Equation~\eqref{eq:master} gives
\begin{align}
\langle\hat B^\dagger\hat B\rangle_t
&=\frac{e^{-\gamma_Bt}}{1+\beta^2},\qquad
\langle\hat D^\dagger\hat D\rangle_t
=\frac{\beta^2}{1+\beta^2},
\notag\\
\langle\hat B^\dagger\hat D\rangle_t
&=\langle\hat D^\dagger\hat B\rangle_t
=\frac{\beta e^{-\gamma_Bt/2}}{1+\beta^2}.
\label{eq:moments}
\end{align}
Transforming back to \((\hat c,\hat A)\) yields
\begin{subequations}
\label{eq:general-energies}
\begin{align}
E_c(t)
&=\omega
\frac{\left(\beta^2+e^{-\gamma_Bt/2}\right)^2}
{(1+\beta^2)^2},
\\
E_B(t)
&=\omega
\frac{\beta^2\left(1-e^{-\gamma_Bt/2}\right)^2}
{(1+\beta^2)^2}.
\end{align}
\end{subequations}
The charger output and battery input powers,
\(P_c=-\dot E_c\) and \(P_B=\dot E_B\), are
\begin{subequations}
\label{eq:powers}
\begin{align}
P_c(t)
&=\frac{\omega\gamma_0}{1+\beta^2}
e^{-\gamma_Bt/2}
\left(\beta^2+e^{-\gamma_Bt/2}\right),
\\
P_B(t)
&=\frac{\omega\beta^2\gamma_0}{1+\beta^2}
e^{-\gamma_Bt/2}
\left(1-e^{-\gamma_Bt/2}\right).
\end{align}
\end{subequations}
A larger \(\beta\) shortens the bright-mode lifetime and can increase transient power, but it also enhances waveguide loss. Indeed,
\begin{equation}
E_B(\infty)
=\omega\frac{\beta^2}{(1+\beta^2)^2}
\leq\frac{\omega}{4},
\label{eq:general-final-energy}
\end{equation}
because
\((1+\beta^2)^2-4\beta^2=(1-\beta^2)^2\geq0\).
The bound is attained at
\begin{equation}
\beta=1.
\label{eq:energy-optimum}
\end{equation}

This condition maximizes the asymptotic stored energy for
Eq.~\eqref{eq:initial}, but not necessarily the peak power or an arbitrary
finite-time charging functional.

To connect Eq.~\eqref{eq:energy-optimum} to impedance matching, define the
collective battery linewidth
\begin{equation}
\gamma_a=\beta^2\gamma_0
\end{equation}
and the normalized dynamical impedances \cite{PhysRevResearch.4.L042023,Wang2024}
\begin{subequations}
\label{eq:impedances}
\begin{align}
Z_c(\nu)&=\frac{\gamma_0}{2}+i(\nu-\omega_c),\\
Z_B(\nu)&=\frac{\gamma_a}{2}+i(\nu-\omega_a).
\end{align}
\end{subequations}

These are inverse-response parameters rather than literal lumped-element
impedances. The conjugate-matching condition
\begin{equation}
Z_B(\nu)=Z_c^*(\nu)
\label{eq:conjugate-match}
\end{equation}
requires
\begin{equation}
\gamma_a=\gamma_0,
\qquad
\nu_m=\frac{\omega_c+\omega_a}{2}.
\label{eq:detuned-matching}
\end{equation}
Thus, detuning shifts the matching frequency but leaves the linewidth
condition unchanged:
\begin{equation}
\beta=1
\quad\Longleftrightarrow\quad
\alpha=\frac{1}{\sqrt N}.
\label{eq:matching}
\end{equation}

At resonance, frequency-domain matching coincides with the asymptotic-energy
optimum in Eq.~\eqref{eq:general-final-energy}. Away from resonance, it need
not coincide with optimal transient capture.

On resonance at matching,
\begin{equation}
\gamma_B=\gamma_0+\gamma_a=2\gamma_0,
\label{eq:matched-linewidth}
\end{equation}
independently of \(N\), and
\begin{subequations}
\label{eq:matched-powers}
\begin{align}
P_c(t)&=\frac{\omega\gamma_0}{2}
\left(e^{-\gamma_0t}+e^{-2\gamma_0t}\right),\\
P_B(t)&=\frac{\omega\gamma_0}{2}
\left(e^{-\gamma_0t}-e^{-2\gamma_0t}\right).
\end{align}
\end{subequations}
The corresponding energies are
\begin{subequations}
\label{eq:matched-energies}
\begin{align}
E_c(t)&=\frac{\omega}{4}
\left(1+e^{-\gamma_0t}\right)^2,\\
E_B(t)&=\frac{\omega}{4}
\left(1-e^{-\gamma_0t}\right)^2,
\end{align}
\end{subequations}
so that
\begin{equation}
E_c(\infty)=E_B(\infty)=\frac{\omega}{4},
\qquad
\omega\langle\hat a_n^\dagger\hat a_n\rangle_\infty
=\frac{\omega}{4N}.
\label{eq:steady-energy}
\end{equation}

Thus, one half of the initial energy remains in the charger and battery and
the other half is emitted. Here \(E_B\) denotes mean stored energy, not
automatically ergotropy for the single-photon initial state. For a coherent
charger state, linear passive dynamics preserves coherence and the battery
ergotropy equals its mean energy
\cite{Allahverdyan2004,PhysRevLett.132.210402,KOSSAKOWSKI1972247}.

\emph{\textbf{Detuned capture and circuit realization}.---}
For a finite detuning satisfying Eq.~\eqref{eq:detuning-validity}, the
engineered collective channel in Eq.~\eqref{eq:master} remains valid. In a
frame rotating at \(\omega_c\), the single-excitation amplitudes satisfy
\begin{equation}
\frac{d}{dt}
\begin{pmatrix}u_c\\u_A\end{pmatrix}
=
\begin{pmatrix}
-\gamma_0/2 & -\sqrt{\gamma_0\gamma_a}/2\\
-\sqrt{\gamma_0\gamma_a}/2 & -\gamma_a/2-i\Delta
\end{pmatrix}
\begin{pmatrix}u_c\\u_A\end{pmatrix},
\label{eq:detuned-amplitude-equation}
\end{equation}
with \(u_c(0)=1\) and \(u_A(0)=0\). Defining
\begin{equation}
\Gamma=\gamma_0+\gamma_a,\qquad
\chi=\sqrt{\Gamma^2-4\Delta^2
+4i\Delta(\gamma_a-\gamma_0)},
\label{eq:chi-dimensional}
\end{equation}
we obtain
\begin{equation}
u_A(t)=
-\frac{2\sqrt{\gamma_0\gamma_a}}{\chi}
e^{-\Gamma t/4-i\Delta t/2}
\sinh\left(\frac{\chi t}{4}\right).
\label{eq:detuned-battery-amplitude}
\end{equation}

The capture probability and battery energy are therefore
\begin{align}
\eta(t;\gamma_a,\Delta)
&=\langle\hat A^\dagger\hat A\rangle_t
=\frac{4\gamma_0\gamma_a}{|\chi|^2}
e^{-\Gamma t/2}
\left|\sinh\left(\frac{\chi t}{4}\right)\right|^2,
\label{eq:detuned-efficiency}\\
E_B(t)&=\omega_a\eta(t;\gamma_a,\Delta).
\label{eq:detuned-energy}
\end{align}

Equation~\eqref{eq:detuned-efficiency} recovers
\(E_B(t)/\omega\) in Eq.~\eqref{eq:general-energies} for \(\Delta=0\).
For \(\Delta\neq0\), except in singular decoupled limits, the nominal dark
component couples to the radiative channel and
\begin{equation}
\lim_{t\rightarrow\infty}E_B(t)=0.
\label{eq:no-detuned-asymptotic-storage}
\end{equation}

Detuned storage must therefore capture the transient energy by switching off
the waveguide coupling near its maximum.

Introducing
\begin{equation}
r=\frac{\gamma_a}{\gamma_0}=\beta^2,\qquad
\delta=\frac{\Delta}{\gamma_0},\qquad
\tau=\gamma_0t,
\end{equation}
and
\begin{equation}
q=\sqrt{(1+r)^2-4\delta^2+4i\delta(r-1)},
\label{eq:q-dimensionless}
\end{equation}
the capture efficiency becomes
\begin{equation}
\eta(\tau;r,\delta)
=\frac{4r}{|q|^2}e^{-(1+r)\tau/2}
\left|\sinh\left(\frac{q\tau}{4}\right)\right|^2.
\label{eq:dimensionless-efficiency}
\end{equation}

\begin{figure}[t]
\centering
\includegraphics[width=0.75\columnwidth]{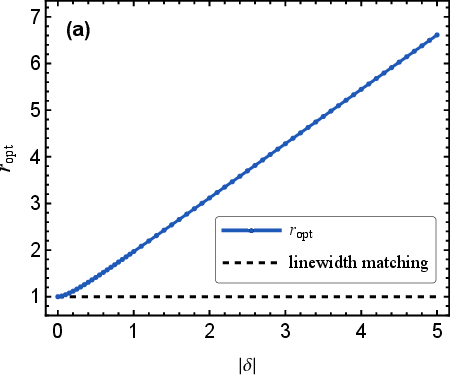}
\includegraphics[width=0.80\columnwidth]{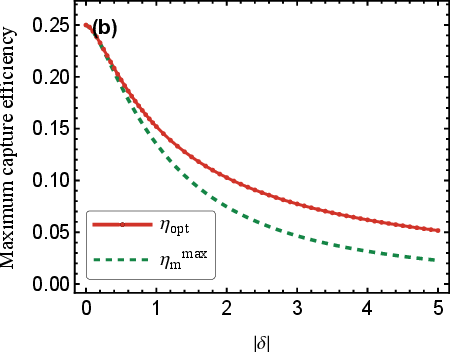}
\caption{\label{fig:detuned-optimization}
Detuned energy capture within the collective-channel regime
\(\max\{\gamma_B,|\Delta|\}\ll\mathcal B\) and
\(|\Delta|d_{\max}/v_g\ll1\).
(a) Optimal linewidth ratio
\(r_{\mathrm{opt}}=\gamma_a/\gamma_0\) versus
\(|\delta|=|\omega_a-\omega_c|/\gamma_0\); the dashed line denotes linewidth
matching, \(r=1\).
(b) Unconstrained maximum capture efficiency \(\eta_{\mathrm{opt}}\) and
matched maximum \(\eta_{\mathrm m}^{\max}\).
The two coincide at resonance but separate for finite detuning.}
\end{figure}

For the dimensionless results below, the validity conditions become
\begin{equation}
|\delta|\ll\frac{\mathcal B}{\gamma_0},
\qquad
|\delta|\gamma_0\frac{d_{\max}}{v_g}\ll1.
\label{eq:dimensionless-validity}
\end{equation}
The detuning range displayed in Fig.~\ref{fig:detuned-optimization} is chosen
within this collective-channel window.

The unconstrained finite-time optimum is
\begin{align}
\eta_{\mathrm{opt}}(\delta)
&=\max_{r>0,\,\tau>0}\eta(\tau;r,\delta),
\label{eq:optimal-detuned-efficiency}\\
r_{\mathrm{opt}}(\delta)
&=\underset{r>0}{\operatorname{arg\,max}}\,
\max_{\tau>0}\eta(\tau;r,\delta),
\label{eq:optimal-detuned-coupling}
\end{align}
with an interior optimum satisfying
\begin{equation}
\partial_\tau\eta=\partial_r\eta=0.
\label{eq:detuned-stationary-conditions}
\end{equation}

At resonance, \(r_{\mathrm{opt}}(0)=1\), and the supremum \(1/4\) is approached
as \(\tau\rightarrow\infty\). For \(\delta\neq0\), the optimum occurs at
finite time and generally has \(r_{\mathrm{opt}}\neq1\). Hence,
frequency-domain conjugate matching and transient optimization coincide only
on resonance.

Under the matching constraint \(r=1\), Eq.~\eqref{eq:dimensionless-efficiency}
reduces, for \(|\delta|<1\), to
\begin{equation}
\eta_{\mathrm m}(\tau,\delta)
=\frac{e^{-\tau}}{s^2}
\sinh^2\left(\frac{s\tau}{2}\right),
\qquad
s=\sqrt{1-\delta^2},
\label{eq:matched-underdetuned-efficiency}
\end{equation}
with maximum at
\begin{equation}
\tau_{\mathrm m}=\frac{2}{s}\operatorname{artanh}(s).
\label{eq:matched-underdetuned-time}
\end{equation}
For \(|\delta|>1\),
\begin{equation}
\eta_{\mathrm m}(\tau,\delta)
=\frac{e^{-\tau}}{\Omega^2}
\sin^2\left(\frac{\Omega\tau}{2}\right),
\qquad
\Omega=\sqrt{\delta^2-1},
\label{eq:matched-overdetuned-efficiency}
\end{equation}
whose first, and therefore global, maximum under the decreasing exponential
envelope occurs at
\begin{equation}
\tau_{\mathrm m}=\frac{2}{\Omega}\arctan(\Omega).
\label{eq:matched-overdetuned-time}
\end{equation}
At \(|\delta|=1\),
\begin{equation}
\eta_{\mathrm m}(\tau,1)
=\frac{\tau^2}{4}e^{-\tau},
\qquad
\tau_{\mathrm m}=2,\qquad
\eta_{\mathrm m}^{\max}=e^{-2}.
\label{eq:matched-critical-efficiency}
\end{equation}
Thus,
\begin{equation}
\eta_{\mathrm m}^{\max}(\delta)
=\eta_{\mathrm m}[\tau_{\mathrm m}(\delta),\delta]
\label{eq:maximum-matched-efficiency}
\end{equation}
decreases from \(1/4\) as detuning increases and is generally lower than the
unconstrained \(\eta_{\mathrm{opt}}\).

As shown in Fig.~\ref{fig:detuned-optimization}, detuning shifts the transient
optimum toward a more strongly coupled collective battery mode and separates
finite-time optimization from conjugate matching.

In the circuit realization, Eq.~\eqref{eq:matching} becomes
\begin{equation}
\sum_{n=1}^{N}\kappa_n=\kappa_c,
\qquad
\kappa_n=\frac{\kappa_c}{N}
\quad\text{for identical battery units}.
\label{eq:circuit-matching}
\end{equation}
Using Eq.~\eqref{eq:individual-linewidth}, the weak-coupling relation
\(\kappa_n\propto C_{0n}^2\) gives
\begin{equation}
C_{0n}\propto N^{-1/2},
\label{eq:coupling-capacitance-scaling}
\end{equation}
up to corrections from the total resonator capacitance. Detuning is controlled
through \(L_a\) or \(C_a\), while a tunable coupler can disconnect the battery
at the capture time \(t_*\).

At resonant matching and in a frame rotating at the common circuit frequency
\(\Omega_r\), the quantum Langevin equations are
\cite{PhysRevA.31.3761}
\begin{align}
\dot{\hat c}
&=-\frac{\kappa}{2}(\hat c+\hat A)
+\sqrt{\kappa}\,\hat b_{\rm in}(t),
\notag\\
\dot{\hat A}
&=-\frac{\kappa}{2}(\hat c+\hat A)
+\sqrt{\kappa}\,\hat b_{\rm in}(t),
\label{eq:qle}
\end{align}
where
\begin{equation}
\kappa=\kappa_c=\sum_{n=1}^{N}\kappa_n.
\end{equation}
For an initially excited charger,
\begin{subequations}
\label{eq:qle-solutions}
\begin{align}
\langle\hat c^\dagger\hat c\rangle_t
&=\frac{1}{4}\left(1+e^{-\kappa t}\right)^2,\\
\langle\hat A^\dagger\hat A\rangle_t
&=\frac{1}{4}\left(1-e^{-\kappa t}\right)^2.
\end{align}
\end{subequations}
These results reproduce Eq.~\eqref{eq:matched-energies} under
\(\Omega_r\leftrightarrow\omega\) and \(\kappa\leftrightarrow\gamma_0\);
the complete moment equations are given in the Supplemental Material.

\emph{\textbf{Conclusion}.---}
We have studied a transmission-line quantum battery consisting of one charger and \(N\) harmonic-oscillator storage units coupled through a common waveguide channel. At fixed single-unit coupling, the hybrid bright-mode linewidth grows as \(N\alpha^2\). On resonance, the long-time mean battery energy is maximized at \(\beta=\alpha\sqrt N=1\), corresponding to equal charger and collective-battery linewidths. The required scaling \(\alpha=N^{-1/2}\) regulates rather than eliminates collective radiation, fixing the bright-mode linewidth at \(2\gamma_0\). For one initial charger excitation, the charger and battery each retain one quarter of the initial mean energy.

For detunings within the nonsecular bandwidth of the engineered collective channel, conjugate matching retains \(\gamma_a=\gamma_0\) but shifts the matching frequency to \((\omega_c+\omega_a)/2\). Detuning mixes the bright and nominally dark modes, eliminating asymptotic storage in the time-independent model. The relevant objective is then finite-time capture: frequency-domain matching and transient optimization coincide on resonance but generally separate away from it. The collective-channel description requires
\(\max\{\gamma_B,|\Delta|\}\ll\mathcal B\) and
\(|\Delta|d_{\max}/v_g\ll1\); outside this regime, secularization suppresses
the cross damping.

A circuit implementation uses spatially separated \(LC\) resonators satisfying
\(\sum_n\kappa_n=\kappa_c\), with coupling capacitances scaling as
\(N^{-1/2}\). Tunable couplers can retain the detuned transient energy by
disconnecting the battery near the optimal capture time. Local losses, phase
mismatch, finite bandwidth, and propagation delays constitute the principal
corrections beyond the ideal collective Markovian model.

\emph{\textbf{Acknowledgments}.-}This work is supported by the National Natural Science Foundation of China ( Grant Nos. 62065009 and 61565008 ).

\bibliography{references}
\bibliographystyle{unsrturl}
\end{document}